\documentclass[aps, prb, twocolumn, superscriptaddress]{revtex4-2}

\usepackage[utf8]{inputenc}
\usepackage{comment}
\usepackage{physics}

\usepackage[colorlinks=true, linkcolor=green, citecolor=green]{hyperref}
\usepackage{xfrac}
\usepackage{xcolor}
\usepackage{breqn}
\usepackage{amsfonts}
\usepackage{mathtools}

\newcommand{\HFt}{\hat{\mathcal{H}}_F(t)}
\newcommand{\HF}{\hat{\mathcal{H}}_F}
\newcommand{\kett}[1]{\ket{#1}\!\rangle}
\newcommand{\braa}[1]{\langle\!\bra{#1}}

\begin{document}

\title{Two-photon resonance cascade in a driven particle in a box: Emergent three-level universality}

\author{Vijay Ganesh Sadhasivam}
\email{vgs23@cam.ac.uk}
\affiliation{ Yusuf Hamied Department of Chemistry\string, University of Cambridge\string, Lensfield Road\string, Cambridge\string, CB2 1EW\string, UK }
\author{Stuart C.~Althorpe}
\email{sca10@cam.ac.uk}
\affiliation{ Yusuf Hamied Department of Chemistry\string, University of Cambridge\string, Lensfield Road\string, Cambridge\string, CB2 1EW\string, UK }

\begin{abstract}
We show that a periodically driven particle in a one-dimensional box exhibits a cascade of isolated two-photon resonances at intermediate drive strength, interspersed among a background of predominantly single-photon resonances. At each such resonance, the quantum dynamics is accurately captured by an effective three-level Hamiltonian which, after appropriate rescaling, assumes a universal form. By comparing different confining potentials and drive operators, we show that the emergence of this cascade is controlled by the level-spacing structure of the undriven Hamiltonian and the scaling of the nearest-neighbour matrix elements of the drive-operator. Finally we show that a two-photon resonance corresponds to a transition between  disconnected regions around a \textit{classical resonance} in the semiclassical phase space consistent with resonance-mediated dynamical tunnelling.  
\end{abstract}

\maketitle

\begin{comment}
Correct \(\Delta_n\) and the factor of two in \(G_n\)

Say Figure 3 selects the three largest subspace weights\[
W_\alpha^{(n)}=\sum_{k=n}^{n+2}|\langle k|u_\alpha(0)\rangle|^2,
\]not simply the three highest IPRs.

Fix Eq. (23), which currently double-counts the Fourier phase.

Remove the statement that the relevant quasienergy differences remain constant with \(g\).

Describe the \(p,q\) classification as a favourability argument, not a strict proof.
\end{comment}

\section{Introduction}
The formal treatment of the quantum dynamics of periodically driven systems has been an important line of research for more than five decades \cite{grifoni1998driven,bukov2015universal}. Building on the mathematical theory of differential equations with periodic coefficients, Shirley \cite{shirley1965solution} developed a nonperturbative treatment of a two-level system in an oscillatory field, while Sambe \cite{sambe1973steady} subsequently formulated the general theory of periodically driven quantum systems. In direct analogy with the theoretical tools used to describe charged particles in spatially periodic lattices, this framework allowed the definition of Floquet states and quasienergies as the counterparts of eigenstates and energies in time-independent systems \cite{zel1967quasienergy,sambe1973steady}. Over the years, these tools have led to the theoretical prediction of novel dynamical phenomena in systems ranging from anharmonic oscillators \cite{BREUER1991249} to optical lattices \cite{holthaus2016floquet}, spin chains \cite{lazarides2014equilibrium} and Bose–Hubbard systems \cite{eckardt2005superfluid}. Several of these predictions have since been experimentally realised, owing to an ever-increasing degree of quantum control over ultracold atoms and other quantum platforms \cite{weitenberg2021tailoring,kierig2008single, lignier2007dynamical,zhang2017observation,aidelsburger2013realization}.

A major body of work concerns driven noninteracting one-dimensional systems \cite{grifoni1998driven}, which have provided a theoretical basis for studying related phenomena in driven many-body systems. One such system, the quantum kicked rotor, has served as a prototype model for understanding dynamical localisation \cite{casati1979stochastic,moore1995atom}. In contrast to the diffusive growth of momentum expected classically, its quantum dynamics becomes exponentially localised in momentum space \cite{izrailev1990simple}. This phenomenon was subsequently related to Anderson localisation \cite{Anderson1958} through a mapping of the Floquet eigenvalue problem onto a one-dimensional disordered lattice \cite{fishman1982chaos,grempel1984quantum}, in which disorder localises the wavefunction in real space.

A related form of drive-induced localisation, known as coherent destruction of tunnelling \cite{grossmann1991coherent}, arises at quasienergy crossings for specific drive parameters and was originally proposed in a model of a driven double-well potential. This mechanism was later extended to driven many-body optical lattices \cite{eckardt2005superfluid}, where the resulting suppression of tunnelling can be used to control the superfluid-to-Mott-insulator transition \cite{zenesini2009coherent}. A complementary form of dynamical control is provided by Kapitza stabilisation \cite{kapitza1951dynamic}: in the high-frequency limit, the drive generates a time-averaged effective potential capable of stabilising an otherwise unstable configuration. This mechanism has also been demonstrated in a strongly interacting spinor Bose gas \cite{hoang2013dynamic, gerving2012non} and has become a paradigmatic example of high-frequency effective-Hamiltonian physics \cite{lerose2019prethermal}. In many-body systems, such high-frequency regimes have attracted particular interest \cite{goldman2014periodically,bukov2015universal, abanin2017effective,Rubio2020floquet,Mori2016rigorous} because the effective dynamics can persist in long-lived prethermal states before drive-induced heating sets in.

In this work, we consider the quantum dynamics of a monochromatically driven particle confined to a one-dimensional box and demonstrate a hierarchy of two-photon processes arising from emergent three-level dynamics at intermediate drive strengths. Previous research on this system \cite{lin1986external} has largely interpreted its dynamical features through the lens of semiclassical phase-space structures. Early work by Lin and Reichl \cite{reichl1986exact} identified nonlinear resonance zones in classical phase space using action–angle variables and showed that these zones overlap at high drive strengths, resulting in chaotic dynamics. The onset of resonance overlap was further shown to coincide with a Poisson-to-Wigner transition in the quasienergy level-spacing statistics \cite{lin1987transition,Reichl1988spectral}. Galdrikian et al.~considered the dynamics associated with individual avoided crossings in the Floquet quasienergy spectrum and showed that mixing between Floquet states can produce sharp, nonperturbative multiphoton absorption resonances \cite{galdrikian1995nonlinear, Birnir1993nonperturbative}. Related work identified analogous multiphoton resonances in semiconductor superlattices \cite{holthaus1994ac} and optical lattices \cite{Arlinghaus2010driven, Arlinghaus2012ac}, and showed how they could be exploited for selective harmonic generation \cite{Timberlake1999changes} and controlled interband population transfer.

Here, we instead scan the drive frequency at fixed drive strength and use the resulting resonance structure as a probe of the spectrum and coupling matrix elements of the unperturbed system. At intermediate drive strengths (large enough to produce appreciable resonant mixing but below the onset of widespread resonance overlap), we find that the dominant resonances involve drive-induced superpositions of two successive eigenstates of the unperturbed Hamiltonian. At a distinct set of drive frequencies, however, three successive eigenstates participate. The resulting quantum dynamics remains largely restricted to this three-level subspace, with the intermediate state mediating population transfer between the two outer states. 

We demonstrate that, following an appropriate rescaling, this dynamics is universal across successive members of the three-level cascade and corresponds to coherent two-photon absorption and emission between the outer states. Moreover, our theoretical analysis traces this emergent fragmentation to the combination of the quadratic energy spectrum of the particle in a box and the asymptotic structure of the nearest-neighbour (in energy space) position matrix elements through which the drive couples to the system. Finally, we provide a semiclassical phase-space analysis and show that both the one- and two-photon processes occur within the primary ($N_0=1$) resonance zone in the classification of Lin and Reichl \cite{lin1986external}.

The remainder of the article introduces the driven-box model, characterises its one- and two-photon dynamics, develops the effective three-level description, and examines its microscopic and semiclassical origins.

\section{Multiphoton process from Floquet driving}\label{Sect1}
\subsection{Floquet Resonance Structure}
We consider the following driven Hamiltonian for our discussion in this article:
\begin{align}\label{Ht}
    \hat{H}(t) = \hat{H}_0 + g \:\hat{x} \sin (\omega_F t)
\end{align}
where $\hat{H}_0$ corresponds to the static one-dimensional particle-in-a-box problem
\begin{align}
    \hat{H}_0 = \frac{\hat{p}^2}{2m} + V(\hat{x}),
\end{align}
with
\begin{align}
    V(x) = \begin{cases} 0 \quad |x|<L\\
    \infty \quad |x|\geq L.
    \end{cases}
\end{align}
While early works on this model were largely theoretical \cite{reichl1986exact,Reichl1988spectral}, experimental advances in optical trapping of ultracold atoms \cite{PhysRevLett.110.200406, PhysRevX.6.041058,navon2016emergence, navon2021quantum} have enabled Bose-Einstein condensates to be confined in a box trap and driven by a spatially uniform oscillating force \cite{martirosyan2024observation}(corresponding to potentials linear in the position). These developments therefore provide a promising route for the experimental realisation of our findings in this work. For the rest of this article, we set $m=1$ and $L=1$ in atomic units where $\hbar=1$. By the Floquet theorem, the solutions to the time-dependent Schr\"{o}dinger equation
\begin{align}
    \hat{H}(t) \ket{\psi(t)} = i\hbar \frac{d}{dt} \ket{\psi(t)}
\end{align}
are of the form
\begin{align}
    \ket{\psi_\alpha(t)} = e^{-i\epsilon_\alpha t/\hbar}\ket{u_\alpha(t)},
\end{align} 
where $\ket{u_k(t)}$ is periodic with the same periodicity as the drive, $\ket{u_k(t)} = \ket{u_k(t+T)}$. Substituting this form into the TDSE allows us to define the \textit{Floquet Hamiltonian}
\begin{align}
    \HFt := \hat{H}(t) - i\hbar \frac{d}{dt}
\end{align}
which satisfies the eigenvalue problem
\begin{align}
    \HFt \ket{u_\alpha(t)} = \epsilon_\alpha \ket{u_\alpha(t)}
\end{align}
As per usual convention, we will refer to $\{\epsilon_\alpha, \ket{u_\alpha(t)} \}$ as the Floquet quasienergy and Floquet mode respectively. A more numerically efficient way to obtain this pair is to consider  the eigenvalues and eigenstates of the unitary Floquet operator $\hat{U}_F := \hat{U}(T,0)$ where
\begin{align}
    \hat{U}(t,0) := \mathcal{T}\exp \left \{-\frac{i}{\hbar}\int_0^t \hat{H}(t') dt' \right \}
\end{align}
which satisfies
\begin{align}
    \hat{H}(t) \hat{U}(t,0) = i\hbar \frac{d}{dt} \hat{U}(t,0)
\end{align}
and 
\begin{align}
    \hat{U}_F \ket{u_\alpha(0)} = e^{-i\epsilon_\alpha T/\hbar} \ket{u_\alpha(0)}
\end{align}
for each pair $\{\epsilon_\alpha, \ket{u_\alpha(t)} \}$. The Floquet state over the whole time period can be obtained as:
\begin{align}
    \ket{u_\alpha(t)} = e^{i\epsilon_\alpha t/\hbar} U(t,0) \ket{u_\alpha(0)}
\end{align}
For the discussions in this paper, we obtain the unitary Floquet operator by direct numerical integration in the basis of the eigenstates $\{\ket{n}\}$ of the unperturbed Hamiltonian $\hat{H}_0  = \hat{H}(0)$. For small drive strengths, the Floquet modes are perturbative; they can be mapped one-to-one to the unperturbed eigenstates. At larger drive strengths, the Floquet modes can be generally expected to be arbitrary superpositions of these eigenstates. 

The focus of this work is on the intermediate regime where the Floquet modes can still be reasonably resolved in terms of the unperturbed eigenstates, but they are not perturbative; we determine this regime comparing the off-diagonal matrix elements of the driving term to the natural energy scale of the particle in a box, i.e.
\begin{align}\label{mod_g_condn}
    g |x_{n,n+1}| \sim \frac{\hbar^2\pi^2 }{8mL^2}
\end{align}
The adjacent position matrix elements of the box take the form
\begin{align}\label{xnnp1_box}
    x_{n,n+1} = \frac{16L n(n+1)}{\pi^2 [(n+1)^2-n^2]^2} \rightarrow \frac{4L}{\pi^2} \;\; \text{as} \;\; n \rightarrow \infty
\end{align}
which sets the drive coupling at $g\approx 3$. 

We quantify the effect of the drive using the \textit{ participation ratio} (PR) of each Floquet mode, considered as superpositions of the unperturbed eigenstates. At a reference time $t=0$, for a given Floquet mode $\ket{u_\alpha(t)}$, we have
\begin{align}
    \ket{u_\alpha(0)} = \sum_{n} c_n^{\alpha} \ket{n},
\end{align}
the PR is defined as
\begin{align}
    \text{PR}_\alpha := \frac{1}{\sum_n |c_n^\alpha|^4},
\end{align}
which is always greater than or equal to unity and captures the degree of `hybridisation' of the Floquet mode at $t=0$ with respect to the basis $\{\ket{n}\}$. For instance, $\text{PR}_\alpha =1$ corresponds to the case where the Floquet mode is a single unperturbed eigenstate; a symmetric superposition of $\ket{1}$ and ${\ket{2}}$ with $|c_1^\alpha| = |c_2^\alpha| = 1/\sqrt{2}$ yields $\text{PR}_\alpha = 2$. We compute the maximal value of PR
\begin{align}\label{PR_max}
    \text{PR}_{\text{max}}  = \text{max}_\alpha \;\;\text{PR}_\alpha
\end{align}
across all quasienergies/Floquet modes (upto a certain numerical truncation) to obtain a system-wide diagnostic of the strongest drive-induced hybridisation without having to track individual Floquet modes.

\begin{figure}
    \centering
    \includegraphics[width=\linewidth]{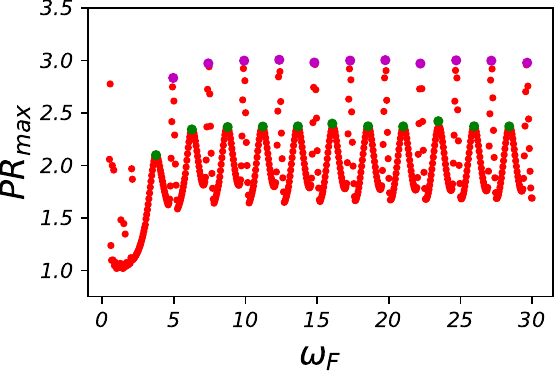}
    \caption{Plots of the maximal value of the  participation ratio (PR) as in \eqref{PR_max} as a function of drive frequency $\omega_F$. The dots marked in green correspond to successive two-level resonances $E_{n+1}-E_n=\hbar\omega_F$, and those marked in purple correspond to successive three-level resonances $E_{n+2}-E_n=2\hbar \omega_F $. }
    \label{fig:PR}
\end{figure}

We keep the coupling strength constant at $g=3$, while varying the frequency $\omega_F$ of the drive and plot the dependence of $ \text{PR}_{\text{max}} $ on $\omega_F$ in Fig.~\ref{fig:PR}. The value of $ \text{PR}_{\text{max}} $ hovers around 2 for sufficiently large frequencies (comparable to the energies of the unperturbed eigenstates) with two classes (indicated in green and purple) of characteristic maxima at distinct frequencies. We identify these frequencies as the drive-mediated one-photon and two-photon resonance between pairs of eigenstates given by
\begin{align}
    \hbar \omega_F = E_{n+1} - E_n
\end{align}
and 
\begin{align}\label{two_ph}
    2\hbar \omega_F = E_{n+2} - E_n
\end{align}
respectively. This provides preliminary evidence for the existence of multiphoton process in the driven particle-in-a-box model. 

\subsection{Effective Two- and Three-level Dynamics}
In order to further investigate this, we represent the Floquet Hamiltonian $\HF$ in the  Floquet–Fourier basis $\ket{n,m}\!\rangle=\ket{n}e^{im\omega_Ft}$ in the extended Hilbert space, also known as \textit{Sambe} space. The matrix elements of $\HF$ in this basis are given as:
\begin{equation}\label{floq_mat_elts}
\begin{split}
    \braa{n,m} \HF \kett{n',m'} = &(E_{n} + m\hbar \omega_F) \delta_{nn'}\delta_{mm'} \\ &+  \frac{gx_{nn'}}{2i} (\delta_{m,m'+1} - \delta_{m,m'-1})
\end{split}
\end{equation}
The equation above indicates that, because of the monochromatic nature of the drive, absorption of multiple photons ought to occur sequentially, i.e. $\kett{n,0} \rightarrow \kett{n',-2}$ transition happens through an intermediate state $\ket{j}$ as $\kett{n,0} \rightarrow \kett{j,-1} \rightarrow \kett{n',-2}$. Although the intermediate state $\ket{j}$ can be arbitrary, because of the power-law decay of the matrix elements $x_{nk}$ as a function of $|n-k|$ for fixed $n$, the dominant coupling of the unperturbed state $\ket{n}$ is generally to the state $\ket{n+1}$ through a one-photon process. We examine the nature of this coupling by considering the reduced subspace spanned by
\begin{align}
    \mathcal{P}_2^n = \{ \kett{n,0}, \kett{n+1,-1}\}
\end{align}
in the Sambe space. 

From \eqref{floq_mat_elts}, the corresponding reduced two-level Floquet Hamiltonian takes the form
\begin{align}\label{2ls_floquet_hamil}
    \hat{\mathcal{H}}_{F,n}^{(2)} = \begin{pmatrix}
    E_n & \frac{gx_{n,n+1}}{2i}\\
    -\frac{gx_{n,n+1}}{2i} & E_{n+1} - \hbar \omega_F
    \end{pmatrix},
\end{align}
after dropping the coupling of these pair of states to other states. We show in \cite{SM} that, at resonance ($E_{n+1}- E_n =\hbar \omega_F$), the coupling with other states does not disturb the two-level structure. The off-diagonal corrections to the two-level approximations indeed vanishes identically (due to the monochromaticity of the drive) at second order in $g$, and as $n\rightarrow\infty$, the diagonal corrections approach the same constant, preserving the resonance. Moreover, the limit is approached rather quickly with increasing $n$, validating the approximation for finite $n$.

Consequently, the Floquet Hamiltonian $\hat{\mathcal{H}}_F$  can be approximately block-diagonalised as
\begin{align}
    \hat{\mathcal{H}}_{F}
    \simeq
    \begin{pmatrix}
        \hat{\mathcal{H}}_{F,n}^{(2)} & 0 \\
        0 & \hat{\mathcal{H}}_F^{(Q)}
    \end{pmatrix}
    =
    \hat{\mathcal{H}}_{F,n}^{(2)}
    \oplus
    \hat{\mathcal{H}}_F^{(Q)},
\end{align}
where $Q$ is the subspace complementary to $\mathcal{P}_2^n$ in the Sambe space. It is straightforward to see that
\begin{align}
    u_{\pm}(t) := \frac{1}{\sqrt{2}} (\kett{n,0} \pm i\kett{n+1,-1})
\end{align}
are approximate eigenstates of $\hat{\mathcal{H}_F}(t)$ with quasienergies 
\begin{align}
    \epsilon_{\pm} = E_n \pm \frac{g|x_{n,n+1}|}{2}
\end{align}

Thus, the emergent two-level fragmentation stabilises the one-photon resonance which is responsible for the first set of PR maxima. This effect can be observed in the quantum dynamics of the driven particle in a box: when the system is initialised at $t=0$ in the state $\ket{\psi(0)} = \ket{n}$, the subsequent dynamics is predominantly confined to the levels $\{\ket{n},\ket{n+1}\}$. This is because
\begin{align}
    \ket{\psi(0)} = \ket{n} = \frac{1}{\sqrt{2}}(u_+(0) + u_-(0))
\end{align}
and hence
\begin{align}
    \ket{\psi(t)} = \frac{1}{\sqrt{2}}[e^{-i\epsilon_+ t/\hbar} u_+(t) + e^{-i\epsilon_- t/\hbar} u_-(t)]
\end{align}

\begin{figure}
    \centering
    \includegraphics[width=\linewidth]{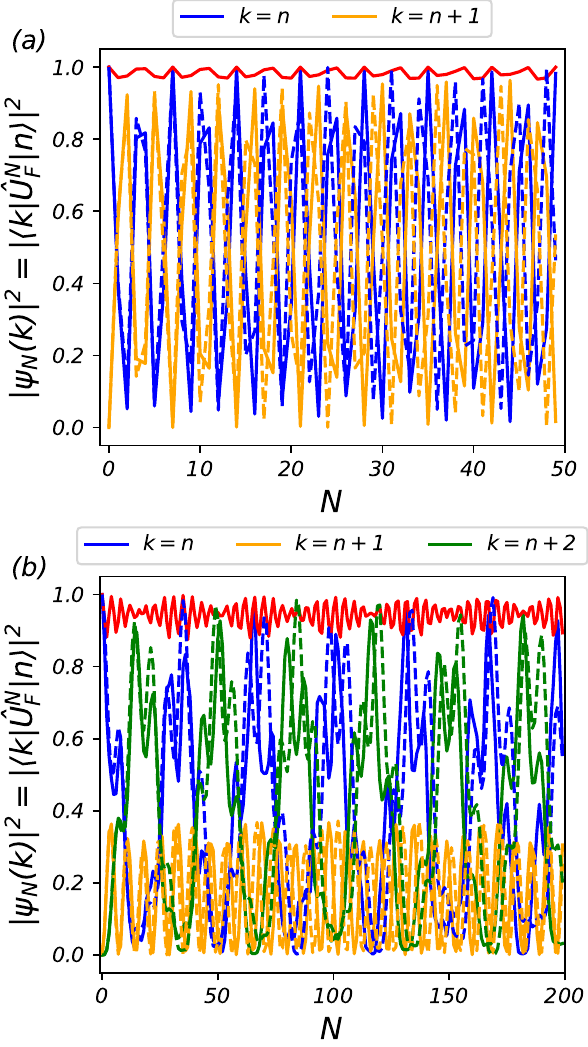}
    \caption{(a) The projection of the wavefunction on the unperturbed basis states $\ket{n}$ and $\ket{n+1}$  at a single-photon resonance $E_{n+1}-E_n=\hbar\omega_F$ for $n=1$. The dashed curves indicate the population obtained from the propagation of the corresponding reduced two-level Hamiltonian. The red curve indicates the total population in the two states. (b) Same as in (a), but the projections are on the states $\ket{n}$, $\ket{n+1}$ and $\ket{n+2}$ at a two-photon resonance $E_{n+2}-E_n = 2\hbar\omega_F$ for $n=5$. Dashed curves indicate population obtained from a three-level approximation and red curve indicates the total population in these three states. }
    \label{fig:Pnt}
\end{figure}

In Fig.~\ref{fig:Pnt}, we show the stroboscopic plots of the occupations $P_k(t)$ in the eigenstates $\{\ket{k}\}$ of the unperturbed system which confirms the two-level nature of the driven dynamics upto a small residual error due to the finite numerical deviation from the resonance condition and higher order coupling to the complementary subspace of $\mathcal{P}_2^n$. Thus, the dominant drive-induced effect in the driven particle in a box in this regime of coupling is an effective two-level dynamics mediated by the absorption and emission of single photons.

However, for drive frequencies that satisfy the two-photon resonance condition \eqref{two_ph}, the two participating states $\{\ket{n}, \ket{n+2}\}$ are not directly connected by the drive. Although neither of the adjacent pairs $\{\ket{n},\ket{n+1}\}$ and $\{\ket{n+1},\ket{n+2}\}$ are in an exact single photon resonance, together they form a coherent two-photon process that connects $\kett{n,0}$ and $\kett{n+2,-2}$. The corresponding dynamics is described by the three-level subspace of the Sambe space spanned by
\begin{align}
    \mathcal{P}_3^n = \{ \kett{n,0}, \kett{n+1,-1}, \kett{n+2,-2}\}
\end{align}
We note here that, while the intermediate state can in principle be any state of the form $\kett{j,-1}$, the choice $j=n+1$ offers the strongest coupling with both $\kett{n,0}$ and $\ket{n+2,-2}$ for the particle in a box system.

The corresponding reduced Floquet Hamiltonian takes the form
\begin{align}
    \hat{\mathcal{H}}_{F,n}^{(3)} = \begin{pmatrix}
    E_n & \frac{gx_{n,n+1}}{2i} &0\\
    -\frac{gx_{n,n+1}}{2i} & E_{n+1} - \hbar \omega_F & \frac{gx_{n+1,n+2}}{2i}\\
    0 & -\frac{gx_{n+1,n+2}}{2i} & E_{n+2}-2\hbar\omega_F
    \end{pmatrix},
\end{align}
once again after dropping coupling with states outside the subspace spanned by $ \mathcal{P}_3^n$. At the two-photon resonance, the levels $\kett{n,0}$ and $\kett{n+2,-2}$ become degenerate; it has been shown \cite{morris1983reduction,RevModPhys.70.1003,RevModPhys.89.015006} that a three-level Hamiltonian with degenerate outer states and vanishing coupling between them, there exists an ordered basis defined by states of the form
\begin{align}
    \ket{D} &= \frac{x_{n+2,n+1}\kett{n,0} + x_{n,n+1}\kett{n+2,-2}}{\Omega} \\
    \ket{B} &= \frac{x_{n+1,n}\kett{n,0} - x_{n+1,n+2}\kett{n+2,-2}}{\Omega}\\
    \ket{I} &= \kett{n+1,-1}
\end{align}
that block diagonalise the reduced Hamiltonian in terms of `bright', `dark' and `intermediate' states $\hat{\mathcal{H}}_F^{(3)}$ as 
\begin{align}\label{3ls_floquet_hamil}
    \hat{\mathcal{H}}_F^{(3)}
    &=
    \begin{pmatrix}
        E_n & 0 & 0 \\
        0 & E_n & \dfrac{g\Omega}{2i} \\
        0 & -\dfrac{g\Omega}{2i} & E_{n+1}-\hbar\omega_F
    \end{pmatrix} \nonumber\\
    &=
    \begin{pmatrix}
        E_n
    \end{pmatrix}
    \oplus
    \begin{pmatrix}
        E_n & \dfrac{g\Omega}{2i} \\
        -\dfrac{g\Omega}{2i} & E_{n+1}-\hbar\omega_F
    \end{pmatrix},
\end{align}
where $\Omega = \sqrt{|x_{n,n+1}|^2 + |x_{n+1,n+2}|^2} $ and $ E_n = E_{n+2}-2\hbar \omega_F$. 

We show in \cite{SM} that the second-order corrections arising from coupling to states outside $\mathcal{P}_3^n$ preserve this three-level structure asymptotically: the diagonal corrections to the energies of the outer states approach the same constant, the corrections to the adjacent (leading off-diagonal) couplings vanish identically due to the monochromaticity of the drive and the direct coupling between the outer states vanish in the limit $n\rightarrow \infty$ at $O(n^{-2})$. Consequently the factorisation of the three-level Hamiltonian $\hat{\mathcal{H}}_{F,n}^{(3)}$ becomes asymptotically exact as $n\rightarrow \infty$ (up to second order in $g$). Moreover, since $\Omega \rightarrow \Omega_\infty = 4\sqrt{2}L/\pi^2$ as $n\rightarrow\infty$ from \eqref{xnnp1_box}, we get, after an energy shift by $E_n$, the following universal three-level Hamiltonian:  
\begin{align}
    \hat{\mathcal{H}}^{(3)}_{F,n} - E_n \;\xrightarrow{\,n\to\infty\,}\; (0) \oplus
\begin{pmatrix}
0 & \dfrac{g\Omega_\infty}{2i} \\[6pt]
-\dfrac{g\Omega_\infty}{2i} & -E_1
\end{pmatrix}
\end{align}
We further show numerically that this approximation stays accurate for finite $n$ in the parameter regime considered here. 

In Fig.~\ref{fig:Pnt}, we plot the occupation $P_k(t)$ in eigenstates $\ket{k}$ of the unperturbed system. For a state starting at $n=5$ at a drive frequency satisfying $E_{n+2}-E_n = 2\hbar\omega_F$, we observe that the population oscillates only between states $\{\ket{n},\ket{n+1},\ket{n+2}\}$ at stroboscopic times. As with the two-level case, the leakage outside this three-level block is small. Thus, at isolated frequencies where \eqref{two_ph} holds, the driven particle in a box exhibits clear driven-mediated two-photon process.

\subsection{Multiphoton Signatures from Quasienergies}
The natural extension of this structure is the existence of systematic higher-order resonances involving more than two photons. Although the corresponding resonance conditions exist at arbitrary drive strength, their effective couplings arise at higher orders in $g$ and become appreciable only at stronger coupling. In this regime, however, the resonance widths increase and neighbouring resonances begin to overlap, causing the Floquet modes to spread over many unperturbed eigenstates and destroying the isolated few-level structure. So, the regime of intermediate coupling to the drive provides a useful window in which one- and two-photon processes are spectrally separated and enable the generation of stable and drive-controlled $N-$level dynamics involving few levels of the unperturbed systems.

In order to demonstrate this, we explore the possibility of a resonance between levels $\ket{n}$ and $\ket{n+q}$, mediated by $p-$photons. Starting from a state $\kett{n,0}$, due to the monochromaticity of the drive, the coupling pathway needs to involve $p-1$ intermediate states as $\kett{n_0 = n,0} \rightarrow\kett{n_1,-1} \rightarrow \cdots \rightarrow \kett{n_p = n+q, -p}$. Because of the structure of the drive operator $\hat{x}$, $|n_{i+1}-n_i|$ needs to be odd, which forces $q$ and $p$ to be both odd or both even. For the case $p<q$, at least one of the transitions $\kett{n_i,k} \rightarrow \kett{n_{i+1}, k-1}$ need to be between non-adjacent states (i.e. $|n_{i+1}-n_i|\geq3$), which is suppressed as a power law in comparison to that between adjacent states. 

For the case $p>q$, the transition cannot be monotonically upwards; at least one step involves a transition to a lower state (i.e $n_{i+1}<n_i$) accompanied by the \textit{absorption} of a photon. This is similar to the effect of the \textit{counter-rotating} terms in the quantum Rabi model, which only become relevant in the ultrastrong coupling limit where the coupling between the drive and the system is much stronger than any characteristic frequencies. Since we particularly consider intermediate drive strengths, these processes are also generally unfavourable.  

This implies that the prominent multiphoton resonances occur when $p=q$, with the dominant contribution coming from the path $\kett{n,0}\rightarrow \kett{n+1,-1}\cdot \cdot \cdot \kett{n+p,-p}$ with 
\begin{align}
    E_{n+p} - E_n = p\hbar\omega_F
\end{align}
However, when a $p-$photon resonance of this form happens, there exists a corresponding one- or two-photon resonance which is more favourable. We demonstrate this as follows: suppose $p$ is odd, i.e.~ $p =2j+1$; then we have
\begin{align}
    E_{n+p}- E_n = p\hbar\omega_F \Rightarrow E_{n+j+1}- E_{n+j} = \hbar \omega_F,
\end{align}
implying that, for every frequency $\omega_F$ where a $p-$photon resonance exists (with $p$ odd) between states $\ket{n}$ and $\ket{n+p}$, there exists a corresponding one-photon resonance between states $\ket{n+j+1}$ and $\ket{n+j}$, which is clearly the most favourable at small and intermediate coupling with the drive, because of the relative strength of matrix elements of $\hat{x}$ between adjacent states. Similarly, if $p$ is even, i.e.~$p=2j$, then we have
\begin{align}
     E_{n+p}- E_n = p\hbar\omega_F \Rightarrow E_{n+j+1}- E_{n+j-1} = 2\hbar \omega_F
\end{align}
implying that, for every frequency $\omega_F$ where a $p-$photon resonance (with $p$ even) exists between states $\ket{k}$ and $\ket{k+p}$ there exists a corresponding \textit{two-}photon resonance between states $\ket{n+j+1}$ and $\ket{n+j-1}$ which is more favourable at low drive strengths. 

\begin{figure} 
    \centering
    \includegraphics[width=\linewidth]{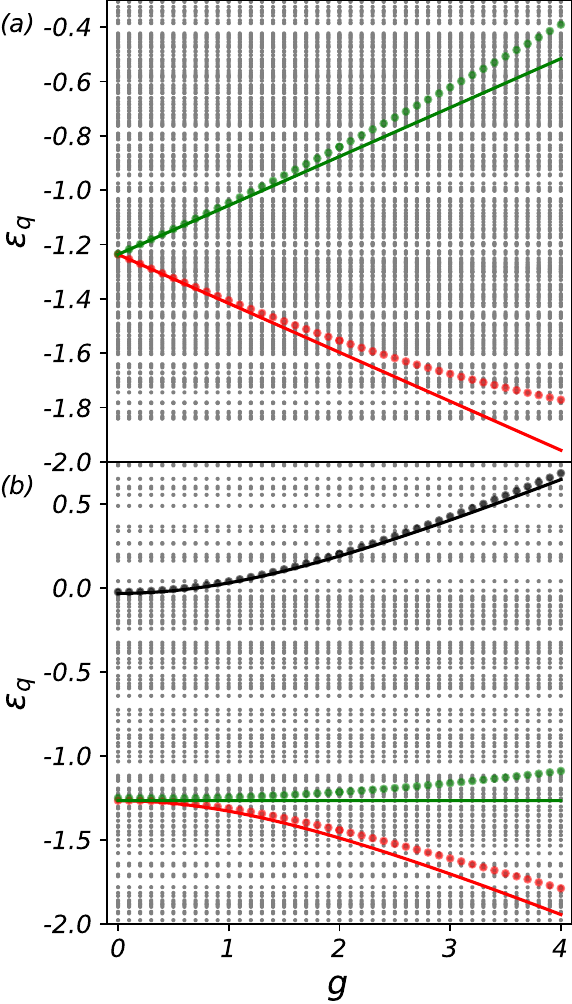}
    \caption{Plots of all quasienergies (in grey) within a given range, as a function of $g$ at fixed values of the drive frequency $\omega_F$ corresponding to one- and two-photon resonances. (a) The red and green dots indicate the quasienergies of the two Floquet states having the largest projection onto the resonant subspace \(\{|n\rangle,|n+1\rangle\}\) at a given $g$ (set to $3$ here). The solid lines indicate those obtained from the reduced Floquet Hamiltonian \eqref{2ls_floquet_hamil} with the red curve indicating the $\epsilon_-$ branch and the green curve indicating the $\epsilon_+$ branch.  The drive frequency is fixed at $\omega_F = E_2-E_1$. (b) Same as in (a), but the quasienergies are of the three Floquet states having the largest projection onto \(\{|n\rangle,|n+1\rangle,|n+2\rangle\}\). Solid lines indicate the quasienergies from \eqref{3ls_floquet_hamil}, with the black, green and red curve indicating $\epsilon_d$, $\epsilon_0$ and $\epsilon_b$ respectively. The drive frequency is set to $\omega_F= (E_7-E_5)/2$.   }
    \label{fig:qE}
\end{figure}

Together, these imply that, in the regime of drive coupling \eqref{mod_g_condn}, the dominant processes are preferentially one-photon and two-photon resonances. We can further verify the corresponding two-level and three-level nature of the problem by considering the respective floquet quasienergies $\epsilon_q$ as a function of the drive strength $g$. For the two-level system at resonance $E_{n+1}-E_n = \hbar\omega_F$, the Floquet quasienergies take the form
\begin{align}
    \epsilon_{\pm} = E_n \pm \left | \frac{gx_{n,n+1}}{2}\right|
\end{align}
from the two-level reduced Floquet Hamiltonian in \eqref{2ls_floquet_hamil}. Thus, the quasienergies scale linearly with respect to $g$. In fig.~\ref{fig:qE}, we plot the quasienergies of the pair of Floquet states with the largest projection onto the resonant subspace \(\{|n\rangle,|n+1\rangle\}\) (since there is no natural ordering in quasienergy space) at the resonance $E_2-E_1=\hbar\omega_F$. As expected, the quasienergies scale linearly with $g$. We also plot the quasienergies obtained from directly diagonalisation of \eqref{2ls_floquet_hamil}, which align closely with those from the full Floquet Hamiltonian.

The dependence of the quasienergies on $g$ is not straightforward in the case of the two-photon resonance approximated by a three-level system. However, in line with the factorisation \eqref{3ls_floquet_hamil}, the quasienergies can be obtained from the reduced Floquet Hamiltonian $\hat{\mathcal{H}}_F^{(3)}$ in \eqref{3ls_floquet_hamil} as
\begin{align}
    \epsilon_i &=  E_n + \frac{\Delta_{n} - \sqrt{\Delta_{n}^2 + 4G_n^2}}{2}\\
    \epsilon_b &= E_n + \frac{\Delta_{n} + \sqrt{\Delta_{n}^2 + 4G_n^2}}{2}\\
     \epsilon_d &= E_n,
\end{align}
where $\Delta_n = E_{n+1} - E_n - \hbar\omega_F$, the detuning with respect to the intermediate state and $G_n = g\sqrt{(|x_{n,n+1}|^2 +|x_{n+1,n+2}|^2)}/2$. We plot the quasienergies of the Floquet states with the largest projection onto \(\{|n\rangle,|n+1\rangle,|n+2\rangle\}\) for the case $n=5$ (i.e. $E_7-E_5 =2\hbar\omega_F$) in Fig.~\ref{fig:qE}. The branch corresponding to $\epsilon_0$ demonstrates a weak dependence with respect to $g$, as expected. The other two branches depend quadratically on $g$ for small values of $g$, and then become linear with $g$. This is because, when $G_n << \Delta_n$, the quasienergies $\epsilon_d$ and $\epsilon_b$ scale as:
\begin{align}
    \epsilon_{b} &\approx E_n - \frac{G_n^2}{|\Delta_{n}|}\\
    \epsilon_b &\approx E_n + |\Delta_{n}| + \frac{G_{n}^2}{|\Delta_{n}|}
\end{align}
which scales as $\sim g^2$. However, when $G_n >> \Delta_n$, 
\begin{align}
    \epsilon_{d/b} \approx E_n + \frac{|\Delta_{n}|}{2} \pm G_n
\end{align}
which scales as $\sim g$. 

We note here that, the deviation of the quasienegies of the full Floquet Hamiltonian $\hat{\mathcal{H}}_F$ from those of the reduced Hamiltonian $\hat{\mathcal{H}}_F^{(2)/(3)}$ is a result of the truncation error arising from the corresponding downfolding approximations. The relative discrepancy between the quasienergy splittings obtained from the full and reduced Floquet Hamiltonians, namely the splitting between ~$\epsilon_+$ and $\epsilon_-$ in the two-level case and that between $\epsilon_b$ and $\epsilon_0$ in the three-level case, remain roughly constant as a function of $g$. As shown in Fig.~\ref{fig:Pnt}, the population is almost entirely contained in the respective subspaces, indicating that the approximation is valid for the regime of $g$ considered in the article. 

\section{Specificity of resonant Floquet fragmentation}
\subsection{Level Curvature and Drive-operator Scaling}
The discussion in the previous section clearly demonstrates that the particle in a box coupled with a monochromatic drive through the position operator constrains the quantum dynamics to a few levels regardless of the frequency of the drive. In this section, we establish the dependence of such a fragmentation of the driven dynamics on the anharmonicity of the system and drive operator. Particularly, we first consider a parametric family of oscillators of the form
\begin{align}\label{param_osc}
    V(x) = x^{2k}
\end{align}
as in \cite{sadhasivam2026origin} coupled to the drive through an operator $\hat{O}$ as in \eqref{Ht}:
\begin{align}\label{TDSE_O}
    \hat{H}(t) = \hat{H}_0 + g \:\hat{O}\sin(w_Ft)
\end{align}
The solutions $\ket{\psi_\alpha(t)}=e^{-i\epsilon_\alpha t/\hbar} \ket{u_\alpha(t)}$ to the TDSE above can be expressed in terms of the Floquet expansion
\begin{align}
    \ket{u_\alpha(t)} = \sum_{m=-\infty}^{\infty}\sum_{k=0}^\infty c_{m,k} \kett{k,m} = \sum_{m=-\infty}^{\infty}\sum_{k=0}^\infty c_{m,k} e^{im\omega_F t}\ket{k}
\end{align}
where $\{\ket{k}\}$ correspond to the eigenstates of the unperturbed Hamiltonian $\hat{H}_0$. In order to quantify the specificity of resonances in the family of anharmonic oscillators \eqref{param_osc}, we consider the solutions $\ket{u_\alpha(t)}$ at a $p-$photon resonance $E_{r+p}-E_r = p\hbar\omega_F$ which lie entirely inside the space of `co-rotating' states \cite{PhysRev.51.652,PhysRev.57.522} of the form $\kett{r+n,-n}$ (see \cite{SM}):
\begin{align}
    \ket{u_\alpha(t)} = \sum_n c_n \kett{r+n,-n} = \sum_n c_n e^{-in\omega_Ft}\ket{r+n}
\end{align}
This essentially corresponds to all the sequential excitations from the state $\ket{r}$, i.e. $n-$levels excited upon the absorption of $n$ photons (which is the most favorable process as detailed in the previous section) and is essentially the multiphoton extension of the \textit{rotating wave approximation} \cite{cohen1992atom}.

\begin{figure*}
    \centering
    \includegraphics[width=\linewidth]{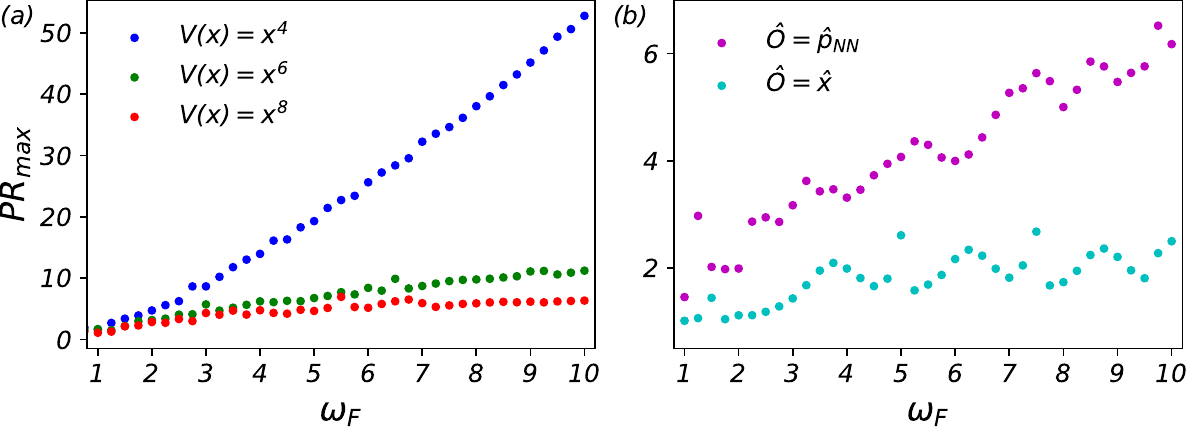}
    \caption{Plots of the maximal value of the participation ratios(PR) with $\omega_F$ for different choices of anharmonic oscillators and drive operators. (a) Maximal PRs for the first three oscillators ($k=2,3,4$) in the family specified by \eqref{param_osc}, showing the approach to confinement. (b) Maximal PRs for the particle in a box driven by the position operator (as in \eqref{Ht}) and the nearest neighbour projection $\hat{p}_{NN}$ of the momentum operator. }
    \label{fig:PR_linear}
\end{figure*}

Substituting this form of the solution into \eqref{TDSE_O}, we get the following equations for the coefficients $c_n$:
\begin{equation}
\begin{split}
    \epsilon_\alpha c_n =  &(E_{r+n} - n\hbar\omega_F)c_n \\&+ \frac{g}{2}(O_{r+n,r+n+1}c_{n+1} + O_{r+n,r+n-1}c_{n-1})
\end{split}
\end{equation}
At this stage, we assume that the resonance is peaked around the state $\ket{r}$, so that we can assume a small spread $\Delta n$ of the coefficients $c_n$ around it, i.e. $\Delta n/r <<1$. Under this assumption, we can expand the energy levels up to quadratic order
\begin{align}
    E_{r+n} \approx E_r + E'_rn + \frac{E''_r}{2}n^2
\end{align}
and set
\begin{align}
    O_{r+n,r+n+1} \approx O_{r+n,r+n-1} \approx O_{r,r+1},
\end{align}
provided the operator matrix elements vary slowly. The above approximation explicitly considers the effect of \textit{level curvature} $E''_r$ on the driven dynamics of the system. At the $p-$photon resonance, this results in the equation (see \cite{SM})
\begin{align}
    \eta_\alpha c_n = \frac{E''_r}{2}n(n-p)c_n + \frac{g O_{r,r+1}}{2} (c_{n+1} + c_{n-1})
\end{align}
(upto a phase), where $\eta_\alpha=\epsilon_\alpha-E_r$. This can be written in the following non-dimensional form:
\begin{align}
    \varepsilon_\alpha c_n = n(n-p)c_n + \lambda_r (c_{n+1} + c_{n-1})
\end{align}
where 
\begin{align}
    \varepsilon_\alpha &= \frac{2\eta_\alpha}{E''_r} \\
    \lambda_r &=  \frac{gO_{r,r+1}}{E''_r}
\end{align}
Within the co-rotating approximation and provided that $\Delta n/r<<1$, the parameter $\lambda_r$ controls the spread of the Floquet states. It can be tuned through the choice of system and drive operator. For the particle in a box, since $E_n = E_1 n^2$, the level curvature $E''_r$ is constant and, as shown in \eqref{xnnp1_box}, the position matrix elements $x_{r,r+1}$ also approach a constant. So, $\lambda_r$ does not change with the energy of the resonant state $E_r$, which explains the symmetric structure of the maximal participation ratio in Fig.~\ref{fig:PR} at each one- and two-photon resonance.

However, for an anharmonic oscillator $V(x)=x^{2k}$, the level curvature and the position matrix elements $x_{r,r+1}$ are not constant; it can be shown using WKB theory that the energy levels scale as $E_r \sim r^{2k/(k+1)}$ and position matrix elements scale as $x_{r,r+1} \sim r^{1/(k+1)}$, so that $\lambda_r$ scales as:
\begin{align}
    \lambda_r \sim r^{3/(k+1)}
\end{align}
We show in the supplementary material \cite{SM} that the spread of the distribution of $c_n$ (and hence the participation ratio) increases with $\lambda_r$ at least as quickly as
\begin{align}
    \Delta n \sim \lambda_r^{1/4}
\end{align}
which implies that the resonance becomes progressively less selective as a function of $\lambda_r$. This means that the invariant structure of the resonances as seen in Fig.~\ref{fig:PR} in the case of the driven particle in a box is unique and in general, breaks for a weaker anharmonicity. 

To further demonstrate this, we plot the maximal participation ratio as a function of drive frequency for a few anharmonic oscillators of the form \eqref{param_osc} coupled to the drive through the position operator, in Fig.~\ref{fig:PR_linear}. The resonance is least sharp for the quartic oscillator as $\lambda_r\sim r$ (the fastest for this family) and the maximal PR grows linearly with the drive frequency. For higher anharmonicity the maximal PR grows progressively more slowly, and in the particle-in-a-box limit, it saturates around a constant ($\approx 2-3$).

We also show in Fig.~\ref{fig:PR_linear} that, when the drive is coupled to the nearest-neighbour (in energy space) projection $\hat{p}_{\text{NN}}$ \footnote{Since the main discussion of this article is on the dependence of the specificity of the resonance as a function of $\hat{O}_{n,n+1}$, we consider the nearest-neighbour projection here as the full momentum operator has appreciable long-range coupling, for instance, between states $\ket{n}$ and $\ket{n+3}$.} of the momentum operator $\hat{p}$ for a particle in a box, the maximal PR does not saturate and indeed grows linearly with the drive frequency. This can be attributed to the structure
\begin{align}
    p_{nm} = im(E_n-E_m) x_{nm},
\end{align}
of the matrix elements of the momentum operator, which, along with the fact that $x_{n,n+1}$ approaches a constant and $E_{n+1}-E_n \sim n$, implies that $\lambda_r$ grows linearly with $r$. Thus, within the validity of this rotating wave approximation, the specificity of the resonance seems to be governed by the parameter $\lambda_r$. Further analytical work is required to establish this dependence concretely.

\subsection{Semiclassical Phase-space Structure}
While $\lambda_r\sim O(1)$ in general leads to a driven quantum dynamics that is confined to a few levels regardless of the driving frequency, the specific choice of a particle in a box coupled to a monochromatic drive through the position operator results in well-resolved and sharp one- and two-photon resonance as demonstrated in section \ref{Sect1}. We provide a description of the underlying semiclassical phase-space structure that explains the universal nature of these resonances. 

%\begin{comment}
\begin{figure*}
    \centering
    \includegraphics[width=\textwidth]{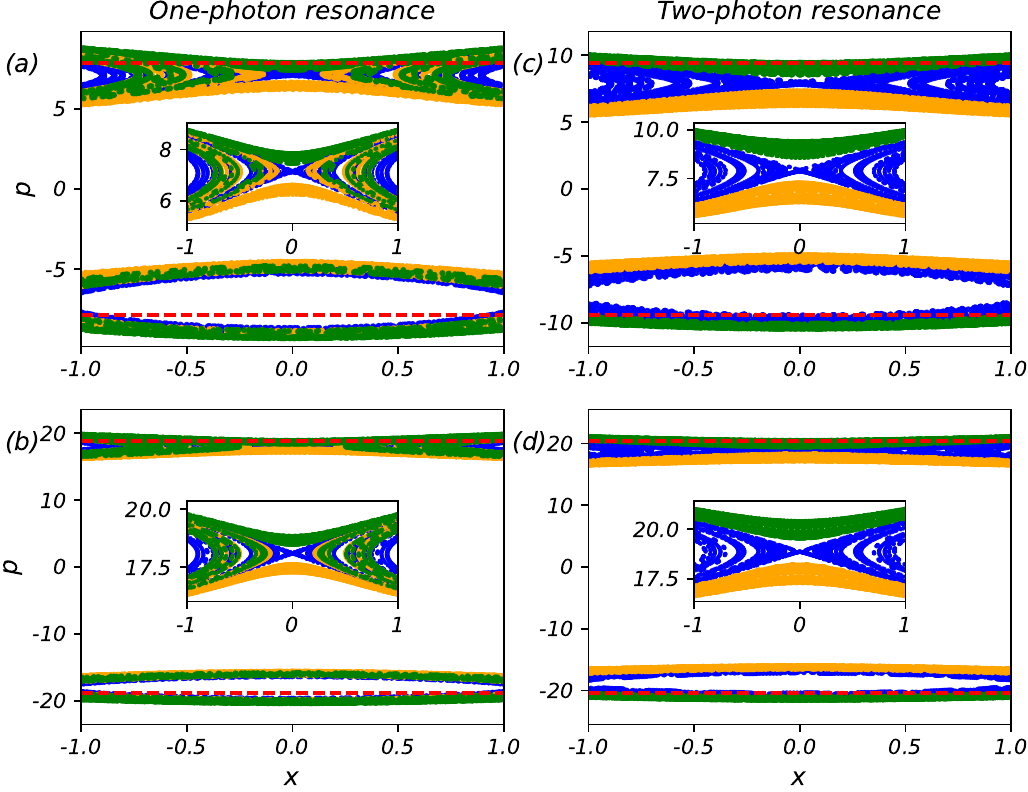}
    \caption{Plots of the stroboscopic section of the classical dynamics of \eqref{Ht_cl}. (a) and (b) correspond to the resonant frequency $\omega_F$ at the one-photon resonance $E_{n+1}-E_n=\hbar\omega_F$ with $n=4$ and $n=11$ respectively. (c) and (d) correspond to the resonant frequency $\omega_F$ at the two-photon resonance $E_{n+2}-E_n=2\hbar\omega_F$ with $n=4$ and $n=11$ respectively. The yellow, green and blue trajectories correspond to those sampled with initial actions $I_n$, $I_{n+2}$ (or $I_{n+1}$ in the one-photon case) and $I_*$ as in \eqref{I*_op} and \eqref{I*_tp}.}
    \label{fig:PSOS}
\end{figure*}
%\end{comment}

Following \cite{sadhasivam2026origin}, we consider the classical driven particle in a box
\begin{align}\label{Ht_cl}
    H(t) = H_0 + g\: x \sin(\omega_Ft)
\end{align}
in action-angle variables defined as
\begin{align}
    I &= \frac{2L|p|}{\pi} \\
    \theta &= \begin{cases}
         \frac{\pi(x+L)}{2L} \quad \quad &p>0\\
        \pi + \frac{\pi(L-x)}{2L} & p<0
    \end{cases}
\end{align}
(see \cite{SM}) which yields
\begin{align}\label{Ht_act_ang}
    H(\theta, I,t) &= \frac{\pi^2I^2}{8mL^2}  - \frac{8gL}{\pi^2} \sin (\omega_F t)\sum_{s \text{ odd}} \frac{\cos (s\theta)}{s^2}
\end{align}
For the unperturbed particle in a box (of length $2L$ in our case), the quantisation condition is simply $I_n = n\hbar$ \cite{KELLER1958180}, so that 
\begin{align}
    E_n = \frac{\pi^2I_n^2}{8mL^2}
\end{align}
The time-dependent part of the Hamiltonian can be written in terms of a `fast' and a `slow' part as
\begin{equation}
\begin{split}
      \sin (\omega_F t)\sum_{s=1,3,5...} &\frac{\cos (s\theta)}{s^2} =\\ &\frac{1}{2}\sum_{s=1,3,5...} \frac{\sin (\omega_Ft + s\theta) + \sin(\omega_F t -s \theta)}{s^2},
\end{split}
\end{equation}
and whenever the phase $\Phi = \omega_F t -s\theta$ is slowly varying, we can neglect the fast term in comparison. The particular choice $s=1$ constitutes the \textit{primary resonance} and we can expect the corresponding term to be slowly varying whenever
\begin{align*}
    \Omega(I_*) := \dot{\theta} = \left.\frac{\partial H}{\partial I}\right|_{I_*} \approx \omega_F
\end{align*}
Since the time-dependent term action-angle Hamiltonian \eqref{Ht_act_ang} is independent of the action, the resonance condition is simply
\begin{align}\label{I*}
    I_*  = \frac{4mL^2\omega_F}{\pi^2}
\end{align}
Defining the local variables $J=I-I_*$ and $\psi=\theta-\omega_Ft$ around this resonance, we obtain the following (see \cite{SM}) classical resonant Hamiltonian
\begin{align}\label{Hres}
    H_{\text{res}}(J,\psi) = \frac{\pi^2}{8mL^2} J^2 + \frac{4gL}{\pi^2}\sin \psi
\end{align}
At a one-photon resonance $E_{n+1}-E_n=\hbar\omega_F$ (which is different from the \textit{classical} resonance $s=1$), we have
\begin{align}
    \frac{\pi^2\hbar^2}{8mL^2}(2n+1) &= \hbar\omega_F = \frac{\pi^2}{4mL^2}I_*\\
    \Rightarrow I_* &= \hbar \left( n+\frac{1}{2} \right)
\end{align}
From the quantisation condition $I_n=n\hbar$, we hence have
\begin{align}\label{I*_op}
    I_* = \frac{I_n + I_{n+1}}{2}
\end{align}
(where we set $\hbar=1$). Similarly, for the two-photon resonance $E_{n+2}-E_n=2\hbar\omega_F$, we have
\begin{align}\label{I*_tp}
    I_* = \hbar(n+1) = \frac{I_n+I_{n+2}}{2} = I_{n+1}
\end{align}
Thus, at fixed $m,g$ and $L$, the coefficients of the resonant Hamiltonian are independent of $I_*$ and $\omega_F$ and the dependence is only through the local variables $J$ and $\psi$. Thus, at each one- and two-photon resonance, \eqref{Hres} is merely centred around different values of $I_*$ as dictated by \eqref{I*_op} and \eqref{I*_tp}, thereby establishing the universality of the classical dynamics around both one- and two-photon resonances. 

We demonstrate this numerically by plotting the phase-space structure at two-different pairs of one-photon and two-photon resonances in Fig.~\ref{fig:PSOS}. The classical trajectories sampled at constant initial action $I_*$ (at the corresponding resonance condition) forms the primary $s=1$ resonance in both cases. The trajectories sampled from initial actions $I_n$ and $I_{n+1}$ overlap with this classical resonant region on both sides of the separatrix in the case of one-photon resonance. 

However, in the case of two-photon resonance, the trajectories from $I_n$ and $I_{n+2}$ lie on opposite sides of the classical resonant region (and the separatrix), forming dynamically distinct phase-space structures. A two-photon mediated $E_n \rightarrow E_{n+2}$ transition thus connects classically disconnected regions and since it is mediated by a primary resonance specified by $I_*=I_{n+1}$, this constitutes a resonance-mediated \textit{dynamical tunneling} \cite{Davis1981quantum,Brodier2001resonance,keshavamurthy2011dynamical}. This phase-space feature is consistent with the fact that the position matrix elements $x_{n,n+2}$ vanish and hence the process is mediated through the level $\ket{n+1}$ as detailed in the previous section.

\section{Discussion and Conclusion}
In this article, we have demonstrated the emergence of two- and three-level fragmentation in the dynamics of a particle in a box coupled to a monochromatic drive through the position operator. This fragmentation occurs at intermediate drive strengths and is mediated by one- and two-photon resonances. By comparing the Floquet quasienergies and population dynamics with those obtained from effective few-level Hamiltonians, we established the emergence of a universal three-level description at successive two-photon resonances.

By extending our analysis to a family of anharmonic oscillators and different drive operators, we identified a dimensionless parameter ($\lambda_r$), determined by the spectral curvature and the strength of the nearest-neighbour coupling, which controls the degree of confinement of the driven dynamics. The universality of these resonances is also reflected in the underlying semiclassical phase-space structure, where the resonant Hamiltonian remains invariant up to a translation of the resonant action.

Our study is an attempt to understand the frequency-dependent response of driven quantum systems in terms of the energy-level spacings and the structure of the matrix elements of the coupling operator. In this respect, the problem is closely related to operator growth, where the spreading of an operator is also determined by the interplay between the energy spectrum and its matrix elements \cite{sadhasivam2026origin}. The present work provides a complementary perspective by showing that the matrix elements of the coupling operator, together with the energy-level spacings, can constrain the driven dynamics to a small number of energy levels.

The confinement identified here is different from conventional dynamical localisation \cite{fishman1982chaos, grempel1984quantum} which is typically attributed to destructive quantum interference that suppresses classical diffusive spreading in momentum space. Our analytical and numerical studies demonstrate the emergence of sharply resolved two-photon processes in the particle-in-a-box limit. Although achieving the degree of confinement required to resolve these resonances remains an experimental challenge., we expect this work to motivate further investigation of this mechanism of emergent confinement and its relation to other types of confinement, including in driven many-body systems. Potential applications of this line of research include the creation and dynamical control of qudits using light and the possibility of steering frequency selective two-photon processes. 

\section{Acknowledgement}
This work was funded by the Leverhulme Trust through a research grant. The authors also acknowledge useful discussions with ChatGPT (OpenAI) that helped in improving the presentation of this manuscript. 

\bibliographystyle{aipnum4-2}
\bibliography{citations_url}

\end{document}

\maketitle
\section{Validity of two-level and three-level approximation}
Consider a Hamiltonian of the form
\[
H = H_0 + V,
\]
with \(H_0\) diagonal and \(V\) off-diagonal and a subspace $P$ spanned by a pair of states $\ket{a}$ and $\ket{b}$:
\[
P = |a\rangle\langle a| + |b\rangle\langle b|,
\]
Defining
\[
Q = 1-P,
\] 
the Hamiltonian may be written in block form \cite{feshbach1958unified,lowdin1951note} as
\[
H =
\begin{pmatrix}
PHP & PHQ \\
QHP & QHQ
\end{pmatrix}.
\]
The effective Hamiltonian in the \(P\)-subspace is
\[
H_{\mathrm{eff}}(E)
=
PHP
+
PHQ\frac{1}{E-QHQ}QHP.
\]
Define the self-energy
\[
\Sigma(E)
=
PHQ\frac{1}{E-QHQ}QHP.
\]
Thus
\[
H_{\mathrm{eff}}(E)
=
PHP+\Sigma(E).
\]
For
\[
H=H_0+V,
\]
and to second order in the coupling between \(P\) and \(Q\), take
\[
QHQ \simeq QH_0Q.
\]
Since \(H_0\) is diagonal,
\[
QH_0Q
=
\sum_{\alpha\in Q}
E_\alpha |\alpha\rangle\langle\alpha|,
\]
so that
\[
\frac{1}{E-QH_0Q}
=
\sum_{\alpha\in Q}
\frac{|\alpha\rangle\langle\alpha|}
{E-E_\alpha}.
\]
Hence
\[
\Sigma(E)
=
PVQ
\left(
\sum_{\alpha\in Q}
\frac{|\alpha\rangle\langle\alpha|}
{E-E_\alpha}
\right)
QVP.
\]
Taking matrix elements in a subspace $S$
\[
\Sigma_{ij}(E)
=
\langle i|\Sigma(E)|j\rangle,
\qquad
i,j\in S,
\]
we get
\[
{
\Sigma_{ij}(E)
=
\sum_{\alpha\in Q}
\frac{
V_{i\alpha}V_{\alpha j}
}{
E-E_\alpha
}
}.
\]
Specifically, for the two-state subspace
\[
P=\{|a\rangle,|b\rangle\},
\]
the self-energy matrix is
\[
\Sigma(E)
=
\begin{pmatrix}
\Sigma_{aa}(E) & \Sigma_{ab}(E) \\
\Sigma_{ba}(E) & \Sigma_{bb}(E)
\end{pmatrix}.
\]
Defining
\[
\delta E_a(E)
\equiv
\Sigma_{aa}(E),
\]
\[
\delta E_b(E)
\equiv
\Sigma_{bb}(E),
\]
and
\[
\Delta_{12}(E)
\equiv
\Sigma_{ab}(E).
\]
Therefore,
\[
{
\delta E_a(E)
=
\sum_{\alpha\in Q}
\frac{
|V_{a\alpha}|^2
}{
E-E_\alpha
}
}
\]
and
\[
{
\delta E_b(E)
=
\sum_{\alpha\in Q}
\frac{
|V_{b\alpha}|^2
}{
E-E_\alpha
}
}.
\]
The off-diagonal correction is
\[
{
\Delta_{12}(E)
=
\sum_{\alpha\in Q}
\frac{
V_{a\alpha}V_{\alpha b}
}{
E-E_\alpha
}
}.
\]
Thus the effective two-level Hamiltonian becomes
\[
H_{\mathrm{eff}}(E)
=
\begin{pmatrix}
E_a+\delta E_a(E)
&
V_{ab}+\Delta_{ab}(E)
\\[6pt]
V_{ba}+\Delta_{ab}^*(E)
&
E_b+\delta E_b(E)
\end{pmatrix}.
\]
The eigenvalues of the bare projected Hamiltonian
\[
PHP
=
\begin{pmatrix}
E_a & V_{ab} \\
V_{ba} & E_b
\end{pmatrix}
\]
are
\[
\epsilon_\pm
=
\frac{E_a+E_b}{2}
\pm
\frac{1}{2}
\sqrt{
(E_a-E_b)^2
+
4|V_{ab}|^2
}.
\]
If we consider the Floquet Hamiltonian $\hat{\mathcal{H}}_F$ and restrict it to a two-level subspace spanned by $\kett{n,0}$ and $\kett{n',-p}$, then the energies $E_a$ and $E_b$ are
\begin{align}
    E_a &= E_n\\
    E_b &= E_{n'} - p\hbar\omega_F
\end{align}
We first evaluate the off-diagonal term
\begin{align}
    \Delta_{ab}(E) = \sum_{\alpha \in Q} \frac{V_{a\alpha}V_{\alpha b}}{E - E_{\alpha}}
\end{align}
Since $\ket{a} = \kett{n,0}$, $V_{a\alpha}\neq0$ iff $\alpha=\kett{k,\pm1}$ and $V_{\alpha,b}\neq0$ iff $\alpha=\kett{k,-p\pm1}$. So, we only have 2 possibilities where this term is non-zero ($p=0,\pm2$), which implies that the two-level approximation is largely accurate provided the diagonal terms do not change much while coupling with the $Q$ sector. We also note here that $p=\pm1$ is the only choice among the values where $\Delta_{ab}(E) = 0$, where $V_{ab}$ is non-zero, because of the monochromatic nature of the drive. Without loss of generality, we set $p=1$ and continue the discussion under that assumption. 

Clearly, the most optimal two-level hybrids are formed when $E_a \approx E_b$, so would ideally like $\delta E_a(E) \approx \delta E_b(E)$. The diagonal correction terms can be evaluated as:
\begin{align}
    \delta E_a(E) &= \sum_{k,\kett{k,1}\in Q} \frac{|V_{nk}|^2}{E-E_k - \hbar \omega_F} + \sum_{k,\kett{k,-1}\in Q}\frac{|V_{nk}|^2}{E-E_k + \hbar \omega_F}  \\
    \delta E_b(E) &= \sum_{k,\kett{k,-2}\in Q} \frac{|V_{n'k}|^2}{E-E_k + 2\hbar  \omega_F} + \sum_{k,\kett{k,0}\in Q}\frac{|V_{n'k}|^2}{E-E_k}
\end{align}
If $E_a = E_b$, we can set $E=E_a = E_n =E_{n'}-\hbar\omega_F$, which simplifies the above expressions to
\begin{align}
    \delta E_a &= \sum_{k} \frac{|V_{nk}|^2}{E_n-E_k - \hbar \omega_F} + \sum_{k\neq n'}\frac{|V_{nk}|^2}{E_n-E_k + \hbar \omega_F}  \\
    \delta E_b &= \sum_{k} \frac{|V_{n'k}|^2}{E_{n'}-E_k + \hbar  \omega_F} + \sum_{k\neq n}\frac{|V_{n'k}|^2}{E_{n'}-E_k -\hbar \omega_F}
\end{align}
We can expect that $|V_{nk}|>|V_{n,k'}|$ if $k'>k$, i.e. matrix elements need to be decaying. Assuming $n'=n+1$, to leading order, these terms can be approximated as:
\begin{align}
    \delta E_a \approx \frac{|V_{n,n-1}|^2}{E_n-E_{n-1}-\hbar \omega_F} + \frac{|V_{n,n-1}|^2}{E_n-E_{n-1}+\hbar\omega_F} = |V_{n,n-1}|^2 \left( \frac{1}{2E_n - E_{n-1} - E_{n+1}} + \frac{1}{E_{n+1}-E_{n-1}} \right)\\
    \delta E_b \approx \frac{|V_{n+1,n}|^2}{E_{n+1}-E_{n+2}-\hbar\omega_F} + \frac{|V_{n+1,n+2}|^2}{E_{n+1}-E_{n+2}+\hbar \omega_F} = |V_{n+1,n+2}|^2 \left(\frac{1}{E_n-E_{n+2}}  + \frac{1}{2E_{n+1} -E_n -E_{n+2}}\right)
\end{align}
The best part about the box levels is that the `spectral curvature' (finite-difference second derivative) of the energy levels $2E_n-E_{n-1}-E_{n+1} = -2E_g$, where $E_g$ is the energy of the ground state of the unperturbed box. Along with the fact that the matrix elements $x_{n,n+1}$ approach a constant
\begin{align}
    |x_{n,n+1}| = \frac{4L}{\pi^2}\left(1 - \frac{1}{(2n+1)^2}\right)  \rightarrow \frac{4L}{\pi^2} \text{ as } n\rightarrow\infty,
\end{align}
we get
\begin{align}
    \delta E_a &\approx \frac{4g^2L}{E_g\pi^4} \left(- \frac{1}{2} + \frac{1}{4n}  \right) \rightarrow -\frac{2g^2L}{E_g\pi^4}\\
    \delta E_b &\approx \frac{4g^2L}{E_g\pi^4} \left(-\frac{1}{4(n+1)} - \frac{1}{2}\right) \rightarrow -\frac{2g^2L}{E_g\pi^4}
\end{align}
for the driven particle in a box, which clearly asserts the validity of the two-level approximation. This property is specific to the choice $n'=n+1$; for other values of $n'$, we cannot take advantage of the constant spectral curvature. 

Now, we consider the three-level effective Hamiltonian which is relevant in the presence of two-photon processes. In this case, the relevant Floquet states that form the projection $P$ are: $\ket{a} = \kett{n,0}, \ket{b} = \kett{n',-1}$ and $\ket{c}=\kett{n'',-2}$. The `bare' Hamiltonian is given as:
\begin{align}
    PHP = \begin{pmatrix}
        E_a \quad V_{ab} \quad 0\\
        V_{ba} \quad E_b \quad V_{bc} \\
        0 \quad V_{cb} \quad E_c
    \end{pmatrix}
\end{align}
where $V_{ac} = V_{ca} = 0$ because $\ket{a}$ and $\ket{c}$ are separated by two photons. Considering the two-photon resonance case between $\ket{a}$ and $\ket{c}$, i.e. $E_{n} = E_{n''} - 2\hbar\omega_F$ (the favourability of this resonance can again be ascertained by considering a two-level effective Hamiltonian and maximal mixing). Under this condition, it has been shown that there exists a basis set formed of a `dark' state $\ket{D}$, a `bright' state $\ket{B}$ and the intermediate state $\ket{b}$ such that:
\begin{align}
    PHP = H_D \oplus \begin{pmatrix}
        E_0 \quad &\sqrt{|V_{ab}|^2+|V_{bc}|^2}\\
        \sqrt{|V_{ab}|^2  +|V_{bc}|^2} \quad &E_b
    \end{pmatrix}
\end{align}
where
\begin{align}
    \ket{B} = \frac{V_{ba} \ket{a} + V_{bc}\ket{c}}{\sqrt{|V_{ba}|^2 + |V_{bc}|^2}} \\
    \ket{D} = \frac{V_{cb}\ket{a} -V_{ab}\ket{c}}{\sqrt{|V_{ba}|^2 + |V_{bc}|^2}}
\end{align}
and $H_D= [E_0]$ with $E_0 =E_a =E_c$ because
\begin{align}
    PHP \ket{D} = E_0 \ket{D}
\end{align}
In order for a similar invariance as in the previous case, we again want the second-order corrections $\delta E_i(E)$ and $\Delta_{ij}(E)$ to be small. The effective Hamiltonian is as follows:
\begin{align}
H_{\mathrm{eff}}(E)
&=
\begin{pmatrix}
E_a+\delta E_a(E)
&
V_{ab}+\Delta_{ab}(E)
&
\Delta_{ac}(E)
\\
V_{ba}+\Delta_{ba}(E)
&
E_b+\delta E_b(E)
&
V_{bc}+\Delta_{bc}(E)
\\
\Delta_{ca}(E)
&
V_{cb}+\Delta_{cb}(E)
&
E_c+\delta E_c(E)
\end{pmatrix}.
\end{align}
As in the two-level approximation, we have $\Delta_{ab}(E) = \Delta_{bc}(E) = 0$. To ensure the preservation of the bright/dark state blocks, we need $\Delta_{ac}(E) \rightarrow 0$ and $\delta E_a(E) \approx \delta E_c(E)$. We have
\begin{align}
    \Delta_{ac}(E) = \sum_{\alpha \in Q} \frac{V_{a\alpha}V_{\alpha c}}{E-E_\alpha}
\end{align}
Since $\ket{a} = \kett{n,0}$, in order for $V_{a\alpha}\neq 0$, we need $\ket{\alpha} = \kett{k,\pm 1}$. In order for $V_{\alpha c}\neq 0$, we need $\ket{\alpha} = \kett{k,-1}$ or $\kett{0,-3}$, which forces $\alpha = \kett{k,-1}$ where $k\neq n'$. Thus
\begin{align}
     \Delta_{ac}(E) = \sum_{k\neq n'} \frac{V_{nk}V_{k n''}}{E-E_k +\hbar \omega_F}
\end{align}
If we set $E=E_a = E_n$, we note that there is no choice of $k$ for which the denominator approaches a constant, thus implying that this term goes to zero as $n\rightarrow\infty$. Now, the corrections to the energies are:
\begin{align}
    \delta E_a  &= \sum_{k} \frac{|V_{nk}|^2}{E_n-E_k - \hbar \omega_F} + \sum_{k\neq n'}\frac{|V_{nk}|^2}{E_n-E_k + \hbar \omega_F} \\
    \delta E_b &= \sum_{k\neq n} \frac{|V_{n'k}|^2}{E_{n'}-E_k - \hbar \omega_F} + \sum_{k\neq n''}\frac{|V_{n'k}|^2}{E_{n'}-E_k + \hbar \omega_F} = \sum_{k\neq n} \frac{|V_{n'k}|^2}{E_n-E_k}  + \sum_{k\neq n''} \frac{|V_{n'k}|^2}{E_n-E_k +2\hbar\omega_F }  \\
    \delta E_c &= \sum_{k\neq n'} \frac{|V_{n''k}|^2}{E_{n''}-E_k - \hbar \omega_F} + \sum_{k}\frac{|V_{n''k}|^2}{E_{n''}-E_k + \hbar \omega_F}=  \sum_{k\neq n'}\frac{|V_{n''k}|^2}{E_n-E_k +\hbar \omega_F} + \sum_{k} \frac{|V_{n''k}|^2}{E_n-E_k + 3\hbar  \omega_F} 
\end{align}
We consider the specific case where $n'=n+1$ and $n''=n+2$, where the dominant contributions to $\delta E_a$ and $\delta E_c$ at are:
\begin{align}
    \delta E_a \approx  \frac{|V_{n,n-1}|^2}{E_n-E_{n-1}-\hbar\omega_F} + \frac{|V_{n,n-1}|^2}{E_n-E_{n-1}+\hbar\omega_F}  = |V_{n,n-1}|^2
\left[
\frac{2}{3E_n-2E_{n-1}-E_{n+2}}
+
\frac{2}{E_n+E_{n+2}-2E_{n-1}}
\right]\\
\delta E_c \approx  \frac{|V_{n+2,n+3}|^2}{E_{n+2}-E_{n+3}-\hbar\omega_F} + \frac{|V_{n+2,n+3}|^2}{E_{n+2}-E_{n+3}+\hbar\omega_F}  = |V_{n+2,n+3}|^2\left[
\frac{2}{E_n+E_{n+2}-2E_{n+3}}
+
\frac{2}{3E_{n+2}-2E_{n+3}-E_n}
\right]
\end{align}
As before, we can show that
\begin{align}
    \delta E_a \approx \frac{4g^2L}{E_g\pi^4} \left(- \frac{1}{3} + \frac{1}{4n+1}  \right) \rightarrow -\frac{4g^2L}{3E_g\pi^4} \text{ as } n \rightarrow\infty\\
    \delta E_c \approx \frac{4g^2L}{E_g\pi^4} \left(- \frac{1}{3} - \frac{1}{4n+7}  \right) \rightarrow -\frac{4g^2L}{3E_g\pi^4} \text{ as } n \rightarrow\infty
\end{align}
For $\delta E_b$, both $k=n-1$ term in the first sum and $k=n+3$ term in the second sum are zero, because of the structure of the position operator, so the dominant contributions already vanish. Now, if we consider $k=n+2$ in the first sum and $k=n$ in the second sum, we get:
\begin{align}
    \delta E_b \approx \frac{|V_{n+1,n+2}|^2}{E_n-E_{n+2}} + \frac{|V_{n+1,n}|^2}{E_{n+2}- E_n} \rightarrow 0 \text{ as } n \rightarrow\infty
\end{align}
Coming back to the term $\Delta_{ac}(E)$ at $E=E_n$, we get
\begin{align}
    \Delta_{ac} = \sum_{k\neq n+1} \frac{V_{nk}{V_{k,n+2}}}{E_n-E_k +\hbar\omega_F}
\end{align}
Since $k=n+1$ does not contribute to this sum, the dominant $O(1)$ contribution is 0. Every other term decays as atleast $1/n$, and these contributions occur in pairs symmetrically around $n+1$ which cancel each other at $O(1/n)$. Hence one can show that the next order of contribution indeed decays as $1/n^2$, which makes the correction rather small. Thus, the three-level structure remains intact at two-photon resonance. 

\section{Mapping resonant quantum dynamics to Mathieu Equation}
Starting with the time-dependent Sch\"{o}dinger equation
\begin{align}
    \hat{H}(t)\ket{\psi(t)} = i\hbar \frac{\partial \psi}{\partial t}
\end{align}
at a $p-$photon resonance $E_{r+p} - E_r = p \hbar\omega_F$, we consider the dynamics of a Floquet state $\ket{\Psi(t)} = e^{-i\hbar \epsilon t/\hbar} \ket{u(t)}$, where $\ket{u(t)}$ is periodic with $u(t+T) = u(t)$ so that
\begin{align}
    \ket{u(t)} = \sum_{n,m} c_{n,m}\kett{n,m}
\end{align}
As mentioned in the main text, we only consider states that are accessible from $\ket{r}$ by $n-$photon resonances, so that
\begin{align}\label{ut_corot}
    \ket{u(t)} = \sum_{n} c_n \kett{r+n,-n} = \sum_n c_n e^{-in\omega_F t} \ket{r+n}
\end{align}
Since $\ket{\Phi(t)}$ is a solution to the TDSE, we have
\begin{align}
    \epsilon c_n = (E_{n+r} - n\hbar \omega_F)c_n + \frac{g}{2i}(O_{r+j,r+j+1}c_{j+1} - O_{r+j,r+j-1}c_{j-1})
\end{align}
which can simplified (after absorbing a phase into $c_n$) as:
\begin{align}
     \epsilon c_n = (E_{n+r} - n\hbar \omega_F)c_n + \frac{g}{2}(O_{r+n,r+n+1}c_{n+1} + O_{r+n,r+n-1}c_{n-1})
\end{align}
We assume
\begin{align}
    E_{r+n} &\approx E_r + E'_r n + \frac{E''_r}{2}n^2\\
  \Rightarrow E_{r+n}  - n\hbar\omega_F        &= E_r + \frac{E''_r}{2}n(n-p)
\end{align}
where the second line follows from the fact that
\begin{align}
    \hbar \omega_F = E'_r + \frac{E''_r}{2}p 
\end{align}
Defining $\eta= \epsilon - E_r$, we have
\begin{align}
    \eta c_n = \frac{E''_r}{2}n(n-p) c_n + \frac{g}{2}(O_{r+n,r+n+1}c_{n+1} + O_{r+n,r+n-1}c_{n-1})
\end{align}
which can be made dimensionless as
\begin{align}\label{mathieu_coeff}
    \varepsilon c_n = n(n-p)c_n + \lambda_r (c_{n+1} + c_{n-1})
\end{align}
where 
\begin{align}
    \varepsilon &= \frac{2\eta}{E''_r}\\
    \lambda_r &= \frac{gO_r}{E''_r}\\
    O_r &\approx O_{r+n,r+n+1} \approx O_{r+n,r+n-1}
\end{align}
Following eqs.~(12) to (14) in \cite{gertjerenken2014trojan} (see also \cite{flatte1996classical}), we define the Fourier representation
\begin{align}
    f(\theta) = \sum_n c_n e^{in\theta} \Rightarrow c_n = \frac{1}{2\pi}\int_0^{2\pi}d\theta \: f(\theta) e^{-in\theta} 
\end{align}
for the coefficients $c_n$, which transforms \eqref{mathieu_coeff} into
\begin{align}
    \left(-\frac{\partial^2}{\partial \theta^2} + ip\frac{\partial}{\partial \theta} + 2\lambda_r \cos \theta\right) f(\theta)= \varepsilon f(\theta)
\end{align}
To get the standard form of the Mathieu equation, we set
\begin{align}
    f(\theta) = e^{ip\theta/2}\chi(\theta)
\end{align}
and $\theta = 2z$ to get
\begin{align}
     \left\{-\frac{\partial^2}{\partial \theta^2} +  2\lambda_r \cos \theta\right\} f(\theta) &= \left(\varepsilon+ \frac{p^2}{4} \right) f(\theta)\\
     \Rightarrow \frac{\partial^2\chi}{\partial \theta^2} + (a-2q\cos 2z) \chi &= 0
\end{align}
where $a=\varepsilon+p^2/4$ and $q = 4\lambda_r$.

When $\lambda_r>>1$, we can approximate the Mathieu equation by a harmonic oscillator \cite{abramowitz1964handbook} around the minimum $\theta_*=\pi$ to get
\begin{align}
    -\frac{1}{2}\frac{\partial^2\chi}{\partial \upsilon^2} + \frac{1}{2}\upsilon^2\chi^2 = \left(\frac{a}{2} + \lambda_r\right) \chi
\end{align}
where $\upsilon=\theta-\pi$, with a ground state solution
\begin{align}
    \chi_0(\upsilon) \sim e^{-\sqrt{\lambda_r}\upsilon^2/2}
\end{align}
Considering the inverse Fourier transform
\begin{align}
    c_n &= \frac{1}{2\pi}\int_0^{2\pi}d\theta \: f(\theta) e^{-in\theta} \sim \int d\upsilon \: e^{-\sqrt{\lambda_r}\upsilon^2/2} e^{i(p/2 -n)\upsilon}\\
   \Rightarrow c_n&\sim \exp \left \{ -\frac{(n-p/2)^2}{2\sqrt{\lambda_r}} \right\}
\end{align}
We note here that $c_n$ corresponds to the coefficient of $\ket{r+n}$ from \eqref{ut_corot}, which implies that the distribution is peaked around $r+p/2$ with a width 
\begin{align}
    \Delta n \sim \lambda_r^{1/4}
\end{align}
Since we are concerned with the \textit{maximal} participation ratio to quantify the specificity of the resonance, we can expect that 
\begin{align}
    \text{PR}_{\text{max}}(\lambda_r)  = \text{max}_\alpha \;\;\text{PR}_\alpha (\lambda_r) \gtrsim O(\lambda_r^{1/4})
\end{align}

\section{Action-angle description of the classical driven particle in a box}
For the particle in a box with the Hamiltonian 
\begin{align}
\hat{H}_0 = \begin{cases}
    \frac{{p}^2}{2m} \quad -L\leq x \leq L\\
    \infty \quad \quad \text{otherwise},
\end{cases}
\end{align}
the action variable can be defined using
\begin{align}
    I = \frac{1}{2\pi} \oint p \:dq
\end{align}
where the momentum $p$ has a constant magnitude $p_0=\sqrt{2mE}$ as a function of energy, so that
\begin{align}
    I(E)  = \frac{2\sqrt{2mE}L}{\pi} = \frac{2Lp_0}{\pi}
\end{align}
and hence
\begin{align}
    H_0 = \frac{\pi^2 I^2}{8mL^2}
\end{align}
To define the angle variable, we use the fact that $(\theta,I)$ constitutes a canonical transformation so that
\begin{align}
    \{\theta,I\} &= \frac{\partial \theta}{\partial x} \frac{\partial I}{\partial p} -  \frac{\partial \theta}{\partial p} \frac{\partial I}{\partial x} = 1\\
    \Rightarrow \frac{\partial \theta}{\partial x} &= \frac{\pi}{2L} \text{   for } p>0
\end{align}
This yields 
\begin{align}
    \theta = \frac{\pi x}{2L} +\theta_0
\end{align}
Choosing $\theta_0$ such that $\theta= 0$ at $x=-L$, we get
\begin{align}
    \theta = \begin{cases}
        \frac{\pi(x+L)}{2L} \quad \quad &p>0\\
        \pi + \frac{\pi(L-x)}{2L} & p<0
    \end{cases}
\end{align}
and hence
\begin{align}
    x(I,\theta) = \begin{cases}
         -L +\frac{2L}{\pi} \theta \quad &0\leq \theta \leq \pi\\
         3L - \frac{2L}{\pi}\theta \quad &\pi\leq \theta < 2\pi 
    \end{cases}
\end{align}
The driven particle in a box
\begin{align}
    H(x,p,t) = H_0 + gx\sin(\omega_Ft),
\end{align}
then takes the form
\begin{align}
    H(I,\theta,t) &= \frac{\pi^2I^2}{8mL^2} - \frac{8gL}{\pi^2} \sin (\omega_F t)\sum_{s \text{ odd}} \frac{\cos (s\theta)}{s^2}\\
    &=\frac{\pi^2I^2}{8mL^2} - \frac{4gL}{\pi^2} \sum_{s=1,3,5...} \frac{\sin (\omega_Ft + s\theta) + \sin(\omega_F t -s \theta)}{s^2}
\end{align}
The primary resonance at the driving frequency $\omega_F$ is then obtained \cite{reichl1986exact, Reichl1988spectral} by setting the phase change of the slowest timescale to zero:
\begin{align}
    \omega_Ft - s\theta \approx 0 
\end{align}
Since we have $\theta(t) \approx \Omega(I)t +\theta_0$, the resonance condition becomes
\begin{align}
    s\Omega(I_*) = \omega_F
\end{align}
where
\begin{align}
    \Omega_*(I_*) = \left .\frac{\partial H}{\partial I}\right|_* = \frac{\pi^2 I_*}{4mL^2} 
\end{align}
and $s=1$ for the primary resonance which gives 
\begin{align}
    I_* = \frac{4mL^2 \omega_F}{\pi^2}
\end{align}
We can describe the dynamics around the resonance by following the slow-varying variables
\begin{align}
    \psi = \theta - \omega_F t\quad \quad J =I-I_*
\end{align}
so that we get
\begin{align}
    \dot{\psi} = \dot{\theta} - \omega_F = \frac{\partial H}{\partial I} - \omega_F \approx \Omega(I_*) + \Omega'(I_*)J -\omega_F=  \Omega'(I_*)J 
\end{align}
and 
\begin{align}
    \dot{J} = -\frac{\partial H}{\partial \psi} \approx -\frac{4gL}{\pi^2}\cos \psi
\end{align}
Together, we can write the resonant Hamiltonian in terms of these variables as
\begin{align}
    H_{\text{res}}(J,\psi) = \frac{\pi^2}{8mL^2} J^2 + \frac{4gL}{\pi^2}\sin \psi
\end{align}

\bibliography{citations}
\bibliographystyle{unsrt}